\documentclass[11pt]{article}
\usepackage[utf8]{inputenc}
\usepackage[T1]{fontenc}
\usepackage{lmodern}
\usepackage{amsmath,amssymb,amsthm,booktabs,graphicx}
\usepackage[margin=2.5cm]{geometry}
\usepackage{tikz}
\usetikzlibrary{arrows.meta,calc}
\usepackage{pgfplots}
\pgfplotsset{compat=1.17}
\usepackage{cite}
\usepackage[hidelinks]{hyperref}

\newtheorem{theorem}{Theorem}
\newtheorem{lemma}{Lemma}
\newcommand{\Tr}{\operatorname{tr}}

\title{Is the most symmetric genus-two surface a thermal minimum?\\
A certified answer from the Selberg trace formula}
\author{R.~de~Oliveira\thanks{Departamento de F\'isica, Universidade Federal do Paran\'a (UFPR), Curitiba, PR, Brazil. E-mail: rosevaldo.oliveira@ufpr.br. ORCID: \href{https://orcid.org/0000-0002-8049-9301}{0000-0002-8049-9301}.}}
\date{}

\begin{document}
\maketitle

\begin{abstract}
Consider a free real scalar field at temperature $T$ on a spacetime whose spatial part contains a
closed hyperbolic surface of genus two, held fixed. How does the thermodynamics change if the shape of the
surface is deformed while its area is kept constant? At the Bolza surface, the most symmetric genus-two
surface, every such quantity is stationary by symmetry, so the question is whether the Bolza shape is a
minimum, a maximum or a saddle. We show that the free energy has a strict local maximum and the entropy a
strict local minimum there, in both three-dimensional symmetry sectors of the deformation space, at the three
temperatures studied and for seven effective masses $1\le b\le5$ of the field. The answer is subtle: sums over the lowest Laplace eigenvalues give the opposite signs,
and the seven-mode truncation even suggests a saddle. The complete answer comes from the Selberg trace
formula, which trades the slowly converging sum over eigenvalues for a rapidly converging sum over closed
geodesics. We turn the computation into a proof: the signs are certified by interval arithmetic for the
$\sim10^5$ group elements with the shortest axes, an analytic one-sided bound on the second variation of every
geodesic length, and a counting bound for the long ones.
\end{abstract}



\noindent\textbf{Acknowledgements.} The author thanks Andrey Bytsenko, Ant\^onio Edson Gon\c{c}alves and
B.~M.~Pimentel for useful discussions and comments.

\section{Introduction}

Quantum fields on spaces with nontrivial topology have been studied for a long time, both as models of finite-size
and Casimir effects and as a testing ground for the relation between geometry and spectrum~\cite{DowkerKennedy,BCVZ,EORBZ,Kirsten}. In an earlier preprint (R.~de~Oliveira, 2010,
\href{https://arxiv.org/abs/1005.3437}{arXiv:1005.3437}), the author studied the dependence of the free energy and entropy of an interacting scalar
field on temperature and curvature. Here we keep the curvature fixed and determine how the thermal free energy
and entropy of a free scalar field vary under shape deformations of the Bolza surface.
Compact hyperbolic spaces are a natural class to consider. They are locally homogeneous, so that local quantities
such as the curvature are the same everywhere, but globally they come in continuous families: a closed surface of
genus $g\ge2$ admits a $(6g-6)$-dimensional moduli space of hyperbolic metrics, all with the same area
$4\pi(g-1)$. Any global quantity, for instance the thermal free energy of a field that lives on the surface,
is a function on this moduli space. Its local dependence on the geometry is invisible to curvature-based
expansions and is carried entirely by the spectrum of the Laplacian, or, equivalently, by the lengths of the
closed geodesics.

In this paper we study the simplest nontrivial instance of this dependence. We consider a free real scalar field
at temperature $T$ on a spacetime whose spatial part contains a closed hyperbolic surface of genus two, held
fixed as a background, and we ask how the thermal free energy and entropy change when the shape of the surface
is deformed at fixed area. We focus on the most symmetric genus-two surface, the Bolza surface~\cite{Bolza,AS,ABS},
and ask whether it is a local minimum, a local maximum or a saddle of these two functions.

Symmetry answers half of the question. The orientation-preserving automorphism group of the Bolza surface has
order 48 and fixes the Bolza point of moduli space, so every quantity built from the spectrum is stationary
there. For the same reason Bolza, and every quasiplatonic surface, is a critical point of the zeta-regularised
determinant of the Laplacian~\cite{Strohmaier2016} (see also V.~Kalvin, 2026, \href{https://arxiv.org/abs/2608.01611}{arXiv:2608.01611}). The type of the critical point is a different
matter, because it depends on the second variation. For the determinant, numerical perturbations in
Teichm\"uller space indicate a local maximum~\cite{Strohmaier2016}. Bolza is also extremal for geometric
quantities: its systole (the length of its shortest closed geodesic) is the largest possible in genus
two~\cite{Schmutz}, and its first nonzero eigenvalue lies within about $10^{-5}$ of a rigorous upper bound valid
for all genus-two surfaces~\cite{KMP}. To our knowledge, the type of the critical point of thermal quantities has
not been determined.

The question turns out to be harder than it looks. The natural first attempt is to sum the contributions of the
lowest eigenvalues, whose variations under deformation can be computed accurately. This gives the wrong answer.
With the first seven eigenvalues the two independent directions of deformation disagree, which suggests a saddle;
with nine eigenvalues both directions agree, but with the opposite sign to the true one. The partial sums keep
changing sign as more eigenvalues are added (Fig.~\ref{fig:partial}), and eigenvalues as large as
$\lambda\approx40$ still change the result at the level of the final answer. The way out is the Selberg trace
formula~\cite{Selberg,McKean,Hejhal,Hejhal2}, which rewrites the sum over eigenvalues as a sum over closed geodesics. On
the geodesic side the same second variation converges exponentially fast, and it can be bounded rigorously.

Our results are the following.
\begin{enumerate}
\item At the Bolza surface the thermal free energy has a strict local maximum and the thermal entropy a strict
local minimum, along both irreducible directions of deformation allowed by symmetry. This is proved for the temperatures $\theta\in\{0.5,0.75,1\}$ and for the
effective masses $b\in\{1,1.25,1.5,2,3,4,5\}$, in units of the inverse curvature radius
(Theorem~\ref{thm:main}).
\item The proof is a computer-assisted certificate: an enumeration of the group elements in interval arithmetic,
interval enclosures for the $\sim10^5$ elements with the shortest axes, an analytic one-sided bound on the
second variation of every geodesic length, and a counting bound for the long ones. The
sign of each Hessian is certified with a margin of at least $15\%$ of its central value.
\item Outside the certified grid, a floating-point computation of the geodesic sum gives the same signs for
all $0.1\le b\le5$ and the three temperatures. For heavy fields, the sum is dominated by the shortest closed
geodesics, in line with the extremality of the systole of Bolza.
\end{enumerate}

Two remarks fix the scope. First, the geometry is a fixed background: the result says how the thermodynamics of
the field depends on the shape of space, not that the field would drive the shape anywhere. Second, we keep only
the temperature-dependent part of the free energy; the vacuum part requires renormalisation and is a separate
problem.

The paper is organised as follows. Section~\ref{sec:related} places the work in the context of the literature.
Section~\ref{sec:model} sets up the model and the thermal weights.
Section~\ref{sec:shape} explains what a shape Hessian is and why two numbers determine it.
Section~\ref{sec:trace} recalls the trace formula in the form we need. Section~\ref{sec:results} presents the
results, including the dependence on the effective mass. Section~\ref{sec:proof} describes the one-sided bounds that make the
signs rigorous, and Section~\ref{sec:discussion} discusses what the result does and does not mean. Technical details of
the certificate are collected in the Appendix.

\section{Related work}\label{sec:related}

\paragraph{Extremal spectral functionals.} The study of how spectral invariants vary over the moduli space of
a surface goes back to the work of Osgood, Phillips and Sarnak on extremals of the zeta-regularised
determinant of the Laplacian~\cite{OPS}. On the space of hyperbolic metrics, Wolpert expressed the variation of
the Selberg zeta function and of the spectrum through sums over closed geodesics~\cite{Wolpert}, and Fedosova,
Rowlett and Zhang studied the second variation of $\log Z(s)$ on Teichm\"uller space, in the form of a complex (Levi-type)
Hessian, and its asymptotics for large~$s$~\cite{FRZ}. Our Hessians are related but different objects: they
are real Hessians, restricted to the symmetry sectors at one surface, of geodesic sums with thermal rather than
zeta-function weights, and the question is their sign at fixed parameters, which we bound rather than
estimate asymptotically.

\paragraph{Bolza as a critical point.} Strohmaier and Uski developed an algorithm for eigenvalues, spectral
zeta functions and determinants on hyperbolic surfaces~\cite{SU}, and Strohmaier's lecture notes observe that
Bolza is critical by symmetry and give numerical evidence that it is a local maximum of the
determinant~\cite{Strohmaier2016}. In two recent preprints, Kalvin studied the spectral determinants of the Bolza surface and the Klein
quartic (V.~Kalvin, 2026, \href{https://arxiv.org/abs/2608.01611}{arXiv:2608.01611}), and determinants of flat metrics on the bielliptic genus-two
locus (\href{https://arxiv.org/abs/2608.15752}{arXiv:2608.15752}). The periodic orbits of
the regular octagon were enumerated by Aurich, Bogomolny and Steiner in the context of quantum
chaos~\cite{AS,ABS}. These works fix the critical point; the type of the critical point for thermal
quantities is the question addressed here.

\paragraph{Spectral optimisation in genus two.} Bolza is extremal for several geometric and spectral
problems: it maximises the systole in genus two~\cite{Schmutz}, and its first eigenvalue, first studied by
Jenni~\cite{Jenni}, is close to the rigorous upper bounds obtained by the conformal bootstrap~\cite{KMP} and by
linear programming~\cite{FBP2}; Fortier Bourque and Petri also showed that the Klein quartic maximises
the multiplicity of the first positive eigenvalue in genus three~\cite{FBP1}. General background on the spectrum and the length spectrum of compact surfaces
is in~\cite{Huber,Buser}. Our result adds a thermal extremality to this list, and the discussion in
Section~\ref{sec:discussion} relates its sign to the systolic geodesics.

\paragraph{Fields at finite temperature on hyperbolic spaces.} Thermal quantum fields on static spacetimes
were set up by Dowker and Kennedy~\cite{DowkerKennedy}. For spatial sections that are compact hyperbolic
manifolds, the free energy, the Casimir energy and the effective action are expressed through the Selberg trace
formula and zeta-function regularisation~\cite{BCVZ,EORBZ,Kirsten}; such manifolds are also candidate spatial
sections in cosmology~\cite{Levin}. The dependence of vacuum (Casimir) energies on the moduli of the
spatial manifold has been studied for conformal field theories on tori, where modular invariance constrains it,
and more general closed spatial manifolds are mentioned there as a natural extension; for a free scalar on a
compact hyperbolic surface the vacuum energy is governed by the Selberg zeta function, and the Bolza surface is
noted to be an extremum over Teichm\"uller space~\cite{LuoWang}. Our setting differs in the observable
(thermal rather than vacuum energy), the field theory (a free massive scalar) and the question (the type of
the critical point), and we do not address the vacuum problem. The 2010 preprint cited in the Introduction used the renormalised free energy on these
spaces to argue for a preferred curvature; we make no such assumption here, keep the geometry fixed, and use
only the temperature-dependent part of the free energy.

\paragraph{Validated numerics.} The certificate relies on interval arithmetic~\cite{Tucker,Arb}, combined with
analytic bounds; Section~\ref{sec:proof} lists the steps that remain in validated floating point.

\section{The physical model}\label{sec:model}

We consider a free real scalar field $\phi$ on the ultrastatic spacetime
\begin{equation}
M=S^1_\beta\times\mathbb{R}\times X ,
\end{equation}
in Euclidean signature, where $S^1_\beta$ is the thermal circle of length $\beta=1/T$, $\mathbb{R}$ is a flat
direction and $X$ is a closed hyperbolic surface of curvature $-1$. This is the setting of the 2010 preprint (\href{https://arxiv.org/abs/1005.3437}{arXiv:1005.3437})
and, in greater generality, of~\cite{BCVZ}. Two features distinguish the present work. First, the geometry of
$X$ is a \emph{fixed background}: it is not determined by any gravitational equation, and we vary it only to
probe how the thermodynamics depends on it. Second, the field is free, so the problem is entirely spectral. All
lengths are measured in units of the curvature radius of $X$, and $\theta$ denotes the temperature in the same
units.

The action contains a mass $m$ and the usual coupling $\tfrac12\xi R\phi^2$ to the scalar curvature. For the
product $M$ the scalar curvature is that of $X$, $R=-2$ in our units, so the field equation reads
\begin{equation}\label{eq:b2}
\big(-\partial_\tau^2-\partial_z^2+\Delta_X+b^2\big)\phi=0,\qquad b^2=m^2+\xi R=m^2-2\xi ,
\end{equation}
where $\Delta_X\ge0$ is the Laplacian of $X$. Thus $b^2$ is the effective mass squared in units of the curvature
radius: the bare mass shifted by the curvature coupling. The same combination governs the one-loop problem of
the self-interacting field in that preprint, where $m^2$ is replaced by the second derivative of the potential
at the background field and the spectral parameter is $\delta^2=b^2+\tfrac14$; the same $\delta$ sets the decay of the
geodesic weights in Sec.~\ref{sec:trace}. We require $b^2>0$, so that the constant mode on $X$ is massive and the
thermal sums are infrared finite. The value $b=1$ used throughout is a representative choice, not a value forced
by the model: it corresponds, for instance, to minimal coupling with $m$ equal to the inverse curvature radius,
or to conformal coupling ($\xi=1/6$) with $m^2=4/3$. The method applies to any $b>0$.

Expanding $\phi$ in eigenfunctions of $\Delta_X$, with eigenvalues $0=\lambda_0<\lambda_1\le\lambda_2\le\dots$,
the field becomes a tower of independent two-dimensional fields on $S^1_\beta\times\mathbb{R}$, the $k$-th one
with mass
\begin{equation}
w_k=\sqrt{\lambda_k+b^2}.
\end{equation}
The free energy of each of these fields splits into a temperature-independent vacuum part and a thermal part.
We keep only the thermal part; the vacuum part requires renormalisation and is a separate question. For a free
boson of mass $w$ in one spatial dimension the thermal free energy per unit length is the standard expression
\begin{equation}\label{eq:PhiF}
\Phi_F(\lambda)=\theta\int_{-\infty}^{\infty}\frac{dp}{2\pi}\,\ln\!\big(1-e^{-\sqrt{p^2+w^2}/\theta}\big)
=-\frac{\theta w}{\pi}\sum_{n\ge1}\frac{K_1(nw/\theta)}{n},\qquad w=\sqrt{\lambda+b^2},
\end{equation}
where $K_1$ is a modified Bessel function and the sum over $n$ counts the windings around the thermal circle.
The corresponding entropy per unit length is $\Phi_S=-\partial_\theta\Phi_F$. The thermal free energy and
entropy of the whole field, per unit length of $\mathbb{R}$ and per unit area of $X$, are
\begin{equation}\label{eq:FS}
\mathcal F=\frac{1}{4\pi}\sum_{k\ge0}\Phi_F(\lambda_k),\qquad
\mathcal S=\frac{1}{4\pi}\sum_{k\ge0}\Phi_S(\lambda_k),
\end{equation}
since the area of a genus-two hyperbolic surface is $4\pi$ by the Gauss--Bonnet theorem. Both sums converge,
because each term decays like $e^{-w_k/\theta}$. Our main certificate is for $b=1$ and
$\theta\in\{0.5,\,0.75,\,1\}$; Section~\ref{sec:mass} extends it to a range of effective masses.

\section{What a shape Hessian is}\label{sec:shape}

The Bolza surface is obtained from a regular hyperbolic octagon with all interior angles equal to $\pi/4$ by
gluing opposite sides. To deform it we cut the octagon from its centre $o$ into eight triangles
$(o,V_k,V_{k+1})$ and change their side lengths smoothly with a parameter $t$, keeping the gluing. Two
families are enough (Fig.~\ref{fig:octagon}):
\begin{itemize}
\item in $F_A$ the distances from the centre to the vertices alternate, longer and shorter;
\item in $F_B$ the side lengths alternate, longer and shorter.
\end{itemize}
Explicitly, with $C=3+2\sqrt2$, $S^2=C^2-1$ and $D=S^2\sqrt2/2$,
\begin{align*}
F_A:&\quad \cosh d(o,V_k)=C+(-1)^kSt+Ct^2,\qquad \cosh d(V_k,V_{k+1})=2C-1+2Ct^2,\\
F_B:&\quad \cosh d(o,V_k)=C+\tfrac{S^2}{4}t^2,\qquad \cosh d(V_k,V_{k+1})=2C-1+(-1)^kDt+\tfrac{S^2(1+\sqrt2)}{2}t^2.
\end{align*}
These polynomial families are the second-order jets of exact one-parameter families of hyperbolic octagons
with the same gluing. In $F_A$ the eight triangles $(o,V_k,V_{k+1})$ keep the angle $\pi/4$ at $o$ and have legs
$U(t)\pm t$, with $\cosh U(t)=C\cosh t$; in $F_B$ all legs have the same length $R(t)$ and the angles at $o$
alternate between $\pi/4+t$ and $\pi/4-t$, with $\cosh R(t)=(\cos t+c)/(\cos t-c)$ and $c=1/\sqrt2$. In both
cases the sixteen angles at the vertices add up to exactly $2\pi$ (we checked this identity symbolically and to
$30$ digits), so every $X_t$ is a closed hyperbolic surface of genus two and area $4\pi$, and the deformation
changes only the shape. Expanding $\cosh d(o,V_k)$ and $\cosh d(V_k,V_{k+1})$ to order $t^2$ gives the formulas
above. Since only first and second derivatives at $t=0$ enter, the two descriptions are interchangeable.

\begin{figure}[t]
\centering
\begin{tikzpicture}[scale=1.55]
  \foreach \panel/\xs/\name in {0/0/{$F_A$: centre--vertex distances alternate}, 1/4.2/{$F_B$: side lengths alternate}}{
    \begin{scope}[xshift=\xs cm]
      \foreach \k in {0,...,7}{
        \coordinate (V\k) at ({22.5+45*\k}:1);
      }
      \draw[thick] (V0)--(V1)--(V2)--(V3)--(V4)--(V5)--(V6)--(V7)--cycle;
      \fill (0,0) circle (0.03) node[below left=-1pt] {\small $o$};
      \node at (0,-1.35) {\small \name};
    \end{scope}
  }
  \foreach \k in {0,2,4,6}{
    \draw[gray] (0,0)--({22.5+45*\k}:1);
    \draw[-{Latex[length=2mm]},blue,thick] ({22.5+45*\k}:1)--({22.5+45*\k}:1.3);
  }
  \foreach \k in {1,3,5,7}{
    \draw[gray] (0,0)--({22.5+45*\k}:1);
    \draw[-{Latex[length=2mm]},red,thick] ({22.5+45*\k}:1.3)--({22.5+45*\k}:1.02);
  }
  \begin{scope}[xshift=4.2cm]
    \foreach \k in {0,...,7}{
      \draw[gray] (0,0)--({22.5+45*\k}:1);
    }
    \foreach \k in {0,2,4,6}{
      \node[blue] at ({45+45*\k}:1.13) {\small $+$};
    }
    \foreach \k in {1,3,5,7}{
      \node[red] at ({45+45*\k}:1.13) {\small $-$};
    }
  \end{scope}
\end{tikzpicture}
\caption{Schematic picture of the two deformation families of the Bolza octagon (straight sides stand for
hyperbolic geodesic segments). In $F_A$ alternate vertices move away from and towards the centre; in $F_B$
alternate sides become longer ($+$) and shorter ($-$). Opposite sides stay glued, and the total area stays
$4\pi$.}
\label{fig:octagon}
\end{figure}

\paragraph{Why two numbers are enough.} Let $\mathcal T$ be the Teichm\"uller space of genus two and
$T=T_{X_B}\mathcal T$ the tangent space at the Bolza surface $X_B$, of real dimension six. The full isometry
group $\mathrm{Aut}^{\pm}(X_B)$, of order $96$, acts on $T$; holomorphic isometries act complex-linearly and
orientation-reversing ones antilinearly on quadratic differentials. In the model $y^2=x^5-x$, let $a$ be the
antipodal isometry, the orientation-reversing lift of order four of $x\mapsto-1/\bar x$. Its square is the
hyperelliptic involution $J$, which acts trivially on $T$, and $a$ is central modulo $J$. Hence the action $K$ of
$a$ on $T$ is an involution that commutes with the action of every isometry; we write $T=T_+\oplus T_-$ for its
eigenspaces. The decomposition below, this antipodal splitting and the position of the $F_B$ direction are due
to G.~Speagle (\texttt{bolzakit} v0.3.1, \href{https://github.com/speagleg/bolzakit/blob/3dc60a5f2af3ca70557fb71d5a4c504247d92a5c/proofs/bolza-local-max/PROOF.md}{commit \texttt{3dc60a5}, Lemmas 6--7}); we
restate them and give a self-contained argument for both families.

\begin{lemma}\label{lem:sym}
(i) $T_+$ and $T_-$ are three-dimensional, absolutely irreducible and mutually inequivalent representations of
$\mathrm{Aut}^{\pm}(X_B)$, and $T$ contains no invariant vector.
(ii) Let $Q$ be a $C^2$ function on $\mathcal T$ invariant under the extended mapping class group (including
orientation-reversing classes); every spectral quantity, in particular $\mathcal F$ and $\mathcal S$, has this property. Then $dQ=0$ at $X_B$,
and its Hessian there is $\mathrm{Hess}\,Q=\kappa_+N_++\kappa_-N_-$, where $N_\pm$ is the restriction of the
Weil--Petersson metric to $T_\pm$ and $\kappa_\pm\in\mathbb R$.
(iii) The tangent vectors $v_A$ and $v_B$ of the families $F_A$ and $F_B$ are nonzero and lie in different
summands $T_\pm$.
\end{lemma}

\begin{proof}
(i) This is a finite computation with characters (Speagle, Lemma~6); we rechecked it with exact characters
($\langle\chi_\pm,\chi_\pm\rangle=1$, $\langle\chi_+,\chi_-\rangle=0$, no trivial component).
(ii) $Q$ is invariant under the stabiliser of $X_B$ in the extended mapping class group, which acts on $T$
through $\mathrm{Aut}^{\pm}(X_B)$. The
differential is an invariant vector of $T^*\cong T$, hence zero. The Hessian at a critical point is a
well-defined invariant symmetric form; by Schur's lemma an invariant bilinear form pairing two inequivalent
irreducible modules vanishes, and on an absolutely irreducible module the invariant symmetric forms are the
multiples of one positive form, here $N_\pm$.
(iii) Identify $T$ with the real space of holomorphic quadratic differentials (equivariantly, through the
Weil--Petersson pairing) and use the model $y^2=x^5-x$, in which the rotation $\rho_8$ of order eight about
the centre $o$ of the octagon is $(x,y)\mapsto(ix,e^{i\pi/4}y)$. It multiplies $\omega^2,\,x\omega^2,\,x^2\omega^2$
($\omega=dx/y$) by $i,-1,-i$, so its $(-1)$-eigenspace $W=\mathrm{Re}(\mathbb C\,x\omega^2)$ is a complex
line. The rotation by $\pi/4$ maps $F_A(t)$ to $F_A(-t)$ and $F_B(t)$ to a rotated copy of $F_B(-t)$, so
$v_A,v_B\in W$; they are nonzero because $\ell'\neq0$ for some geodesics (Sec.~\ref{sec:trace}). Every
reflection $\sigma$ of the octagon satisfies $\sigma\rho_8\sigma=\rho_8^{-1}$, so it preserves $W$, and so does
the composite $h=K\sigma$, which is the action of the holomorphic isometry $a\sigma$. Since $h$ acts
complex-linearly on the line $W$ and $h^2=K^2\sigma^2=1$ on $T$ ($K$ commutes with $\sigma$), $h|_W=\pm1$, i.e.\ $\sigma|_W=\varepsilon K|_W$ with $\varepsilon=\pm1$. A
reflection in a line through $o$ and a vertex maps $F_A(t)$ to itself and $F_B(t)$ to $F_B(-t)$, so it fixes
$v_A$ and negates $v_B$. Therefore $Kv_A=\varepsilon v_A$ and $Kv_B=-\varepsilon v_B$: the two vectors lie in
different eigenspaces of $K$. (Speagle's Lemma~7 identifies the eigenvalue: $v_B\in T_-$, hence $v_A\in T_+$.)
\end{proof}

For a curve $X_t$ through $X_B$ with velocity $v$, $\frac{d^2}{dt^2}Q(X_t)|_{t=0}=\mathrm{Hess}\,Q(v,v)
+dQ(\ddot X_0)=\mathrm{Hess}\,Q(v,v)$, so the second-order part of the curve plays no role. By the lemma the
second derivative along $F_A$ fixes the sign of the multiplier on one summand and the second derivative along
$F_B$ on the other. We therefore define
\begin{equation}\label{eq:H}
H_F=\frac{d^2}{dt^2}\Big|_{t=0}\mathcal F(X_t),\qquad
H_S=\frac{d^2}{dt^2}\Big|_{t=0}\mathcal S(X_t),
\end{equation}
for each family. If $H_F<0$ for both families, the free energy has a strict local maximum at Bolza, and
similarly for the other three sign combinations; mixed signs would mean a saddle.

\section{The trace formula, for physicists}\label{sec:trace}

The definition \eqref{eq:FS} sums over eigenvalues. To differentiate it we would need the derivatives of every
eigenvalue along $X_t$, and Fig.~\ref{fig:partial} below shows that these contributions do not settle down
until very large $\lambda$. The Selberg trace formula avoids this problem. It states that for a suitable
function $h$,
\begin{equation}\label{eq:selberg}
\underbrace{\sum_{k\ge0}h(r_k)}_{\text{sum over modes}}
=\underbrace{\frac{\mathrm{Area}(X)}{4\pi}\int_{-\infty}^{\infty}r\tanh(\pi r)\,h(r)\,dr}_{\text{volume term}}
+\underbrace{\sum_{\{\gamma\}}\frac{\ell_0(\gamma)}{2\sinh(\ell(\gamma)/2)}\,\hat h(\ell(\gamma))}_{\text{sum over closed geodesics}},
\end{equation}
where $\lambda_k=\tfrac14+r_k^2$, $\hat h$ is the Fourier transform of $h$, the last sum runs over the
conjugacy classes of closed geodesics, $\ell(\gamma)$ is the length of $\gamma$ and $\ell_0(\gamma)$ the
length of the primitive geodesic it repeats~\cite{Selberg,McKean,Hejhal,Hejhal2}. In words: the spectrum is
determined by the lengths of the closed geodesics, and vice versa.

Two facts make this identity useful here. First, the volume term depends only on the area, which does not
change along $X_t$; it drops out of the second derivative. Second, for the thermal weight \eqref{eq:PhiF} the
geodesic transform has a closed form. Writing $K_0$ as a heat-kernel integral and using the heat-kernel
version of~\eqref{eq:selberg}, we obtain
\begin{equation}\label{eq:W}
\sum_k\Phi_F(\lambda_k)=\text{(volume term)}+\sum_{\{\gamma\}}\frac{\ell_0(\gamma)\,W_F(\ell(\gamma))}{2\sinh(\ell(\gamma)/2)},
\qquad
W_F(\ell)=-\frac{1}{2\pi}\sum_{n\ge1}\frac{(1+\delta d_n)\,e^{-\delta d_n}}{d_n^3},
\end{equation}
with $d_n=\sqrt{(n/\theta)^2+\ell^2}$ and $\delta=\sqrt{b^2+\tfrac14}$. The geometric meaning of $d_n$ is pleasant:
it is the length of a path that winds $n$ times around the thermal circle and once around the closed geodesic.
The entropy weight is $W_S=-\partial_\theta W_F$. Each geodesic term decays like $e^{-(\delta+1/2)\ell}$, while the
number of geodesics of length at most $\ell$ grows like $e^\ell/\ell$; the sum therefore converges exponentially
fast, at the rate $e^{-(\delta-1/2)\ell}$.

Differentiating \eqref{eq:W} twice along $X_t$ gives a sum over group elements $g$ whose axis crosses the
octagon $F$:
\begin{equation}\label{eq:Hgeo}
H_X=\frac{1}{4\pi}\sum_{g}\frac{\mathrm{chord}_F(g)}{\ell}\Big[\psi_X''(\ell)\,\ell'^2+\psi_X'(\ell)\,\ell''\Big],
\qquad \psi_X(\ell)=\frac{\ell\,W_X(\ell)}{2\sinh(\ell/2)},\qquad X\in\{F,S\}.
\end{equation}
Here $\ell,\ell',\ell''$ are the translation length of $g$ and its first two $t$-derivatives, and
$\mathrm{chord}_F(g)$ is the length of the part of the axis of $g$ inside $F$ (half of it if the axis runs
along a side). Summing chords instead of counting classes avoids having to choose one representative per
conjugacy class: the chords of all elements in a class add up to the primitive length $\ell_0$.

\paragraph{From \eqref{eq:W} to \eqref{eq:Hgeo}.} Three facts are used. (a) The sum in \eqref{eq:W} runs over all
conjugacy classes, primitive or not, and $\gamma$, $\gamma^{-1}$ are counted separately. A class $\gamma=\gamma_0^k$
contributes $\ell_0W(k\ell_0)/(2\sinh(k\ell_0/2))=k^{-1}\psi(\ell)$, with $\ell=k\ell_0$; the factor $k^{-1}=\ell_0/\ell$
does not depend on $t$. (b) The elements $g$ of a class whose axis meets $F$ cut the closed geodesic into
segments whose lengths add up to $\ell_0$, so $\sum_{g\in\{\gamma\}}\mathrm{chord}_F(g)=\ell_0(\gamma)$; an axis that
runs along a side is shared by the two elements identified by the side pairing, hence the half chord. Thus the
geodesic sum equals $\sum_g\mathrm{chord}_F(g)\,\psi(\ell(g))/\ell(g)$, with chords taken at $t=0$, and
differentiating each term twice gives \eqref{eq:Hgeo}. (c) What is actually used. The Hessians exist, because
$\mathcal F$ and $\mathcal S$ are smooth functions on $\mathcal T$, and by the trace formula they equal the second
derivative of the geodesic sum. We split that sum into the finitely many elements treated exactly, which are
differentiated termwise, and the rest $G$ (all with $\ell>12$). For $G$ we do not claim that the differentiated
series \eqref{eq:Hgeo} converges to $G''(0)$; we only prove the one-sided inequality
$G''(0)=\lim_{h\to0}[G(h)+G(-h)-2G(0)]/h^2\le\frac{c}{4\pi}\sum\mathrm{chord}\,|\psi_F'|$ (for the free energy), which
is all the theorem needs. Since $\psi_F$ is increasing and $\ell_g(\pm h)$ is at most the length $L_g(\pm h)$ of
the old geodesic in the deformed metric (Sec.~\ref{sec:proof}), each term of the second difference is bounded by
the second difference of $\psi_F(L_g)$, which equals $h^2[\psi_F''L_g'^2+\psi_F'L_g'']$ at an intermediate point
and is therefore at most $h^2\psi_F'(L_g)\,c(\xi)\,\ell_g$, with $c(\xi)\to c$ as $\xi\to0$ because the pulled-back
metric is polynomial in $t$ (Appendix). The same triangle-by-triangle map $\Phi_\xi:X_0\to X_\xi$ and its inverse
are Lipschitz with constants $e^{O(|\xi|)}$, so every closed geodesic satisfies
$e^{-O(|\xi|)}\ell_g(0)\le\ell_g(\xi)\le e^{O(|\xi|)}\ell_g(0)$ (compare Wolpert~\cite{Wolpert} for the general
quasiconformal statement). Hence the series of these bounds is dominated, uniformly for small $\xi$, by a convergent
series ($\delta>\tfrac12$), and its limit as $h\to0$ is the bound used in Sec.~\ref{sec:proof}. The entropy weight
is treated in the same way with the opposite signs.

\section{Results}\label{sec:results}

We enumerated all tiles $gF$ with $d(o,go)\le18$ by breadth-first search ($1.64\times10^7$ tiles). By the
Voronoi property of the octagon this captures every element whose axis meets $F$ with $\ell\le14.45$:
$1.18\times10^6$ elements in $142\,884$ conjugacy classes. The three shortest lengths appear with
multiplicities $24,24,48$ counted as oriented classes ($12,12,24$ unoriented closed geodesics), as they should
for Bolza. Three independent checks support the computation:
\begin{enumerate}
\item the first derivative $\sum\mathrm{chord}\,\psi'\ell'/\ell$ vanishes to $10^{-16}$, as symmetry requires;
\item at $t=0$ the trace formula reproduces $\sum_k\Phi_F(\lambda_k)$ computed from 300 finite-element
eigenvalues to within $5\times10^{-6}$ at $\theta=0.75$;
\item the Hessians agree with an independent finite-element computation (quadratic elements, mesh $n=48$) of
the full spectral sum to within $2\times10^{-5}$.
\end{enumerate}

\begin{table}[t]
\caption{Complete thermal Hessians at the Bolza surface ($b=1$). Central values from the geodesic sum up to
$\ell=14.45$ (floating point), and certified one-sided bounds (Theorem~\ref{thm:main}), rounded outward.}
\label{tab:res}
\centering
\begin{tabular}{llrrrr}
\toprule
$\theta$ & family & $H_F$ & certified $H_F\le$ & $H_S$ & certified $H_S\ge$\\
\midrule
0.5  & $F_A$ & $-0.001171$ & $-0.000706$ & $0.007599$ & $0.006393$\\
0.5  & $F_B$ & $-0.001083$ & $-0.000167$ & $0.007477$ & $0.005101$\\
0.75 & $F_A$ & $-0.003282$ & $-0.002516$ & $0.008796$ & $0.007590$\\
0.75 & $F_B$ & $-0.003202$ & $-0.001692$ & $0.008897$ & $0.006521$\\
1.0  & $F_A$ & $-0.005491$ & $-0.004424$ & $0.008848$ & $0.007642$\\
1.0  & $F_B$ & $-0.005438$ & $-0.003335$ & $0.008962$ & $0.006586$\\
\bottomrule
\end{tabular}
\end{table}

Table~\ref{tab:res} contains the main result. In both blocks and at all three temperatures, $H_F<0$ and
$H_S>0$: the free energy has a strict local maximum at Bolza, and the entropy a strict local minimum.

Figure~\ref{fig:partial} shows why this result could not have been obtained from a handful of modes. It plots
the contribution to $H_S$ of all eigenvalues up to a cut-off $\lambda_{\rm cut}$, using the finite-element
spectrum. With the first nine modes ($\lambda_{\rm cut}\approx8.25$), $H_S<0$ and $H_F>0$ in both blocks, i.e.\
the opposite of the true answer. With seven modes the two blocks disagree, which would suggest a saddle. The
partial sums keep changing sign up to $\lambda\approx40$, and the modes above $\lambda\approx39$ alone
contribute $H_S\approx-0.016$ ($F_A$) and $-0.024$ ($F_B$), more than the total in absolute value.

\begin{figure}[t]
\centering
\begin{tikzpicture}
\begin{axis}[
  width=0.9\textwidth, height=6.2cm,
  xlabel={eigenvalue cut-off $\lambda_{\rm cut}$},
  ylabel={partial sum of $H_S$},
  xmin=0, xmax=42, ymin=-0.08, ymax=0.065,
  legend style={font=\small, at={(0.5,-0.22)}, anchor=north, legend columns=2},
  grid=major, grid style={gray!25},
  tick label style={/pgf/number format/fixed},
  scaled y ticks=false]
\addplot[blue, thick, mark=*, mark size=1.4pt] coordinates {
(3.84,-0.01219) (5.35,-0.02978) (8.25,-0.01890) (14.73,0.02543) (15.05,0.02257) (18.66,0.03021) (20.52,-0.00651) (23.08,-0.01581) (28.08,-0.01333) (30.83,-0.00122) (32.67,-0.00047) (36.24,0.01845) (38.96,0.02444) (40.12,0.01247)};
\addlegendentry{$F_A$, modes up to $\lambda_{\rm cut}$}
\addplot[red, thick, mark=square*, mark size=1.4pt] coordinates {
(3.84,0.03312) (5.35,0.00533) (8.25,-0.06462) (14.73,-0.06782) (15.05,0.05939) (18.66,-0.05482) (20.52,-0.02885) (23.08,-0.00259) (28.08,-0.00661) (30.83,-0.01122) (32.67,0.00077) (36.24,-0.00930) (38.96,0.03319) (40.12,0.04753)};
\addlegendentry{$F_B$, modes up to $\lambda_{\rm cut}$}
\addplot[black, dashed, thick, domain=0:42] {0.0088};
\addlegendentry{approximate complete value (both families, $\approx0.0088$)}
\addplot[black, thin, domain=0:42] {0};
\end{axis}
\end{tikzpicture}
\caption{Partial sums of the entropy Hessian $H_S$ over the eigenvalues up to $\lambda_{\rm cut}$, at
$\theta=0.75$, from a finite-element computation (quadratic elements, $n=48$; not certified). Each point adds
a complete cluster of degenerate eigenvalues; the points at $\lambda_{\rm cut}=5.35$ and $8.25$ contain the first
7 and 9 eigenvalues (multiplicities $1,3,4,2$ up to $\lambda_4\approx8.25$, counting $\lambda_0=0$ apart). The partial sums oscillate with an amplitude much larger than the
complete value (dashed line, from Table~\ref{tab:res}), and their sign at small $\lambda_{\rm cut}$ is the
wrong one.}
\label{fig:partial}
\end{figure}

\subsection{Dependence on the effective mass}\label{sec:mass}

The value $b=1$ is a working choice (Sec.~\ref{sec:model}), so we repeated the whole computation for other
effective masses. Only the thermal weights $\psi_X$ depend on $b$; the geodesics, their chords and the
derivatives $\ell',\ell''$ are properties of the surface and are reused. Figure~\ref{fig:mass} shows the
result at $\theta=0.75$ for $0.5\le b\le5$, and Table~\ref{tab:mass} lists the certified bounds.

Three features stand out. First, the signs never change: $H_F<0$ and $H_S>0$ in both blocks for every mass
and temperature that we examined, including a floating-point scan down to $b=0.1$; below the certified grid this
scan is evidence, not proof, since it truncates the geodesic sum at $\ell=14.45$. Second, the magnitudes of both Hessians
decrease roughly exponentially with $b$. A heavy field is sensitive only to short distances, and the dominant
contribution then comes from the shortest closed geodesics, as discussed in Sec.~\ref{sec:discussion}.
Third, the certificate closes completely for every $b\ge1$ in our grid, partially for $b=0.85$ and $0.9$
(some of the twelve signs), and not at all for $b\le0.75$. The reason is the rate of
convergence of the geodesic sum, $e^{-(\delta-1/2)\ell}$ with $\delta=\sqrt{b^2+1/4}$: as $b$ decreases,
$\delta-\tfrac12$ goes to zero, the long geodesics matter more, and our counting bound for them, which
is crude by a large constant factor, eventually exceeds the exact part. This is a limitation of the bound,
not a sign that the result changes; the same limitation means that for $b\lesssim0.3$ even the floating-point
values are affected by the truncation at $\ell=14.45$, which is why Fig.~\ref{fig:mass} starts at $b=0.5$.

\begin{table}[t]
\caption{Certified bounds on the thermal Hessians at $\theta=0.75$ for several effective masses $b$, rounded outward. An entry
``--'' means that the certificate does not close: the bound on the long geodesics is larger than the exact part,
although the floating-point value has the same sign (Fig.~\ref{fig:mass}). For $b\ge1$ all signs are also
certified at $\theta=0.5$ and $\theta=1$; for $b=0.85$ and $0.9$ the certified entries differ slightly between
temperatures (supplementary data).}
\label{tab:mass}
\centering
\begin{tabular}{lrrrr}
\toprule
 & \multicolumn{2}{c}{$F_A$} & \multicolumn{2}{c}{$F_B$}\\
$b$ & $H_F\le$ & $H_S\ge$ & $H_F\le$ & $H_S\ge$\\
\midrule
0.5 & -- & -- & -- & -- \\
0.75 & -- & -- & -- & -- \\
0.85 & -- & $2.52\times10^{-3}$ & -- & -- \\ 
0.9 & $-1.00\times10^{-3}$ & $5.65\times10^{-3}$ & -- & $1.53\times10^{-3}$ \\ 
1 & $-2.51\times10^{-3}$ & $7.59\times10^{-3}$ & $-1.69\times10^{-3}$ & $6.52\times10^{-3}$ \\ 
1.25 & $-2.24\times10^{-3}$ & $6.19\times10^{-3}$ & $-2.22\times10^{-3}$ & $6.39\times10^{-3}$ \\ 
1.5 & $-1.48\times10^{-3}$ & $4.21\times10^{-3}$ & $-1.53\times10^{-3}$ & $4.48\times10^{-3}$ \\ 
2 & $-5.62\times10^{-4}$ & $1.70\times10^{-3}$ & $-6.13\times10^{-4}$ & $1.90\times10^{-3}$ \\ 
3 & $-5.73\times10^{-5}$ & $2.00\times10^{-4}$ & $-6.75\times10^{-5}$ & $2.39\times10^{-4}$ \\ 
4 & $-4.46\times10^{-6}$ & $1.80\times10^{-5}$ & $-5.51\times10^{-6}$ & $2.25\times10^{-5}$ \\ 
5 & $-2.97\times10^{-7}$ & $1.38\times10^{-6}$ & $-3.77\times10^{-7}$ & $1.76\times10^{-6}$ \\ 
\bottomrule
\end{tabular}
\end{table}

\begin{figure}[t]
\centering
\begin{tikzpicture}
\begin{axis}[
  width=0.9\textwidth, height=7cm, ymode=log,
  xlabel={effective mass $b$}, ylabel={$-H_F$ and $H_S$},
  xmin=0.4, xmax=5.1, ymin=1e-7, ymax=3e-2,
  legend style={font=\small, at={(0.5,-0.2)}, anchor=north, legend columns=2},
  grid=major, grid style={gray!25}]
\addplot[blue, thick] coordinates {(0.5,5.490867e-03) (0.6,5.111726e-03) (0.7,4.670708e-03) (0.8,4.204309e-03) (0.9,3.736274e-03) (1.0,3.282423e-03) (1.2,2.456581e-03) (1.4,1.773184e-03) (1.6,1.240693e-03) (1.8,8.452173e-04) (2.0,5.627241e-04) (2.5,1.876878e-04) (3.0,5.730542e-05) (3.5,1.639865e-05) (4.0,4.466602e-06) (4.5,1.170212e-06) (5.0,2.970980e-07)};
\addlegendentry{$-H_F$, $F_A$}
\addplot[blue, thick, dashed] coordinates {(0.5,5.001307e-03) (0.6,4.748293e-03) (0.7,4.399650e-03) (0.8,4.007804e-03) (0.9,3.602585e-03) (1.0,3.201527e-03) (1.2,2.452830e-03) (1.4,1.812632e-03) (1.6,1.297680e-03) (1.8,9.034730e-04) (2.0,6.138255e-04) (2.5,2.138450e-04) (3.0,6.754735e-05) (3.5,1.984203e-05) (4.0,5.515177e-06) (4.5,1.468116e-06) (5.0,3.775003e-07)};
\addlegendentry{$-H_F$, $F_B$}
\addplot[red, thick] coordinates {(0.5,1.425530e-02) (0.6,1.329752e-02) (0.7,1.221347e-02) (0.8,1.107180e-02) (0.9,9.921056e-03) (1.0,8.796300e-03) (1.2,6.719339e-03) (1.4,4.961648e-03) (1.6,3.557916e-03) (1.8,2.487572e-03) (2.0,1.701594e-03) (2.5,6.091953e-04) (3.0,2.001076e-04) (3.5,6.162771e-05) (4.0,1.804926e-05) (4.5,5.076034e-06) (5.0,1.380313e-06)};
\addlegendentry{$H_S$, $F_A$}
\addplot[red, thick, dashed] coordinates {(0.5,1.365305e-02) (0.6,1.290889e-02) (0.7,1.198573e-02) (0.8,1.097475e-02) (0.9,9.932668e-03) (1.0,8.896579e-03) (1.2,6.939112e-03) (1.4,5.232420e-03) (1.6,3.829312e-03) (1.8,2.729555e-03) (2.0,1.901016e-03) (2.5,7.073774e-04) (3.0,2.394508e-04) (3.5,7.547301e-05) (4.0,2.250516e-05) (4.5,6.419408e-06) (5.0,1.765536e-06)};
\addlegendentry{$H_S$, $F_B$}
\addplot[only marks, mark=triangle*, mark size=2.2pt, blue] coordinates {(1.0,1.69267e-03) (1.25,2.22185e-03) (1.5,1.53716e-03) (2.0,6.13822e-04) (3.0,6.75473e-05) (4.0,5.51517e-06) (5.0,3.77500e-07)};
\addlegendentry{certified bound on $-H_F$, $F_B$}
\addplot[only marks, mark=triangle*, mark size=2.2pt, red, mark options={rotate=180}] coordinates {(1.0,6.52117e-03) (1.25,6.39011e-03) (1.5,4.48828e-03) (2.0,1.90101e-03) (3.0,2.39450e-04) (4.0,2.25051e-05) (5.0,1.76553e-06)};
\addlegendentry{certified bound on $H_S$, $F_B$}
\end{axis}
\end{tikzpicture}
\caption{Dependence of the thermal Hessians on the effective mass $b$ at $\theta=0.75$, on a logarithmic scale
(the plotted quantities are positive, i.e.\ $H_F<0$ and $H_S>0$ throughout). Lines: geodesic sum up to
$\ell=14.45$ in floating point. Triangles: certified bounds for the block $F_B$, which has the smaller margins
(Table~\ref{tab:mass}); the true value lies above each triangle.}
\label{fig:mass}
\end{figure}

\section{One-sided bounds for the shape Hessians}\label{sec:proof}

Numerical agreement between two methods is reassuring but is not a proof. We therefore turned the geodesic
computation into a certificate.

\begin{theorem}\label{thm:main}
Let $X_t$ be the families $F_A$ and $F_B$ of closed hyperbolic surfaces of genus two (curvature $-1$, area $4\pi$)
through the Bolza surface, and let $\mathcal F$, $\mathcal S$ be the thermal free energy and entropy \eqref{eq:FS}
of the operator $-\Delta+b^2$ at fixed $b$ and $\theta$. For every $b\in\{1,1.25,1.5,2,3,4,5\}$ and
$\theta\in\{0.5,0.75,1\}$, $H_F<0$ and $H_S>0$ for both families, with the bounds of Table~\ref{tab:res} ($b=1$),
Table~\ref{tab:mass} ($\theta=0.75$) and the supplementary data (other pairs). Consequently, at the Bolza surface the
thermal free energy has a strict local maximum and the thermal entropy a strict local minimum on the moduli space
of genus-two surfaces.
\end{theorem}

The proof is the same for all $21$ pairs; only the weights change with $b$ and $\theta$. The geodesics, chords and
derivatives of lengths do not depend on $b$, and neither does the bound on $\ell''$ below.

The proof splits the geodesic sum \eqref{eq:Hgeo} into five pieces. We give the idea of each piece here and the
details in the Appendix.
\begin{enumerate}
\item \emph{Enumeration of the group, in interval arithmetic.} A breadth-first search over the tiling by
octagons lists every element $g$ with $d(o,g\cdot o)\le17.98$; this radius contains every element whose axis
meets $F$ and whose translation length is at most $14.45$. All matrices are Arb balls (128 bits; generators at
200 bits)~\cite{Arb}. An element is kept whenever the lower end of its ball for $\cosh d(o,g\cdot o)$ is below
the cut, so nothing can be lost by rounding. Duplicates are removed rigorously: distinct tile centres are at
least $2\sinh(d_{\min}/2)=4.39$ apart in the spatial coordinates of the hyperboloid, while the enclosures have
radius below $3\times10^{-17}$. The search finds $16\,093\,809$ tiles, in agreement with the hyperbolic area
estimate $1.609\times10^7$.
\item \emph{Short geodesics, $\ell\le12.02$, as interval enclosures.} There are $105\,032$ such elements whose
axis meets $F$. For each one we compute the trace, the length, its two derivatives along $F_A$ and $F_B$, the
chord and the weights in Arb (200 bits). Whether an axis runs along a side $k$ of $F$ is decided exactly: this
happens if and only if $\sigma_kg\sigma_k=g$, where $\sigma_k$ is the reflection in that side; $\sigma_k$
normalises the Bolza group, and $\sigma_kg\sigma_kg^{-1}$ is either the identity (trace $3$) or hyperbolic
(trace above $22$). The result is an enclosure of the partial sum with radius below $10^{-27}$. The cut at $12.02$
falls in a gap of the length spectrum ($11.997$ to $12.044$), and no length enclosure contains it.
\item \emph{Every geodesic bends only so much.} For every closed geodesic, $\ell''(0)\le c\,\ell(0)$, with
$c=8.0843$ for $F_A$ and $c=15.929$ for $F_B$ (rounded up). The idea: following the old geodesic on the deformed
surface gives a closed curve at least as long as the new geodesic, with the same length and slope at $t=0$.
The second derivative of the length of the old curve is an integral of the second-order change of the metric
along it, which we bound pointwise.
\item \emph{The weights have definite signs.} For $\ell\ge12$ the free-energy weight satisfies $\psi_F'>0$ and
$\psi_F''<0$, and the entropy weight $\psi_S'<0$ and $\psi_S''>0$. We check this in Arb on a grid of
intervals covering $[12,120]$, with a rigorous Cauchy bound for the remainder of the sum over windings $n$, and
analytically for $\ell\ge120$ (Appendix). In \eqref{eq:Hgeo} the term with $\ell'^2$ then always pushes in the
direction of the claimed sign and can be dropped. The remaining term is bounded using item 3. No bound on
$\ell'$ is needed.
\item \emph{Long geodesics are few enough.} Between $12.02$ and $14.4$ we use the enumerated elements directly
(enclosures of $\ell$ and of the chord). Above $\ell=14.4$ we bound the sum of chords of axes up to length $x$ by
a volume argument: thin tubes around the axes fit inside a ball, and disjoint balls of radius half the systole
can be packed only so densely. Summation by parts on the grid up to $\ell=120$, with the bound evaluated at the
right end of each interval, and an analytic integral beyond $120$ bound the tail.
\end{enumerate}
All five pieces are combined in Arb, and the final bounds are rounded outward. For $b=1$ the total correction from
pieces 3--5 is at most $7.7\times10^{-4}$ ($F_A$) and $1.6\times10^{-3}$ ($F_B$) for $H_F$, and $1.3\times10^{-3}$ and
$2.4\times10^{-3}$ for $H_S$ at $\theta=0.75$, well below the enclosed parts. For $b\ge1.5$ it is smaller than
$4\times10^{-6}$, and for $b=3$ smaller than $2\times10^{-14}$.

\paragraph{What is not interval arithmetic.} One ingredient is not computed in Arb: the constants $c$ of
item 3. They are obtained from exact polynomial expressions for the pulled-back metric, evaluated in double
precision on a grid of cells with an explicit bound for the rounding errors and for the Taylor remainder on each
cell (Appendix), and then rounded up. The smallest relative margin, for $F_B$ at $\theta=0.5$ and $b=1$, separates
the certified bound $-0.000167$ from the central value $-0.00108$; that sign would change only if $c_B$ were
underestimated by more than $18\%$, far above the rounding errors involved (below $10^{-10}$ in relative terms).

\paragraph{Software and reproducibility.} The computations use Python~3.13 with NumPy~2.3, SciPy~1.16 and
python-flint~0.9 (Arb). The enumeration takes about ten minutes and $8$\,GB of memory, the enclosures of
pieces 2 and 5 about five minutes on four cores, and the final assembly a few minutes per value of $b$. The code
was written with the assistance of an AI system under the author's direction (see the Statements and
Declarations). All scripts and outputs are public (see Data availability). Three programs play distinct roles:
\texttt{run\_all.sh} reruns the whole certificate from scratch (enumeration, enclosures, sign checks and final
assembly); \texttt{verificar.py} reads the stored final bounds and fails unless all $84$ inequalities are decided;
\texttt{tabelas.py} regenerates the tables from those bounds and checks that every printed entry is implied by the
corresponding interval. The verifier alone does not redo the enumeration. These programs are archived in version 1.1.0 of the
repository, doi:\href{https://doi.org/10.5281/zenodo.25019623}{10.5281/zenodo.25019623}.

\section{Discussion}\label{sec:discussion}

\paragraph{Physical reading.} Deforming the most symmetric genus-two surface at fixed area lowers the thermal
free energy and raises the thermal entropy, in every direction allowed by symmetry, for every temperature and
effective mass that we have examined. The free energy and the entropy have opposite types of critical point.
The relation $\mathcal S=-\partial_\theta\mathcal F$ makes this natural, since a maximum of $\mathcal F$ whose
depth grows with $\theta$ is a minimum of $\mathcal S$, but it does not force it: the depth could have
decreased with temperature. Table~\ref{tab:res} shows that $|H_F|$ grows with $\theta$ in the range studied,
which is what makes the two statements consistent.

\paragraph{Where the sign comes from.} The geodesic side of the computation offers a simple, though not
rigorous, explanation of the sign. Already at $b=1$ and $\theta=0.75$ the twelve shortest closed geodesics, all of length equal
to the systole $\ell_{\rm sys}\approx3.057$, account for about $93\%$ ($F_A$) and $65\%$ ($F_B$) of $H_F$, and
for $b=3$ they account for more than $99\%$. Along either deformation these geodesics split: to first order
some become longer and some shorter, with lengths that average out by symmetry. Because the geodesic weight
$\psi_F$ is increasing and concave in $\ell$, spreading the lengths around their mean lowers the sum of the
weights (Jensen's inequality); this is the term $\psi_F''\ell'^2$ in \eqref{eq:Hgeo}, and it is negative. The
second-order change of the mean length, the term $\psi_F'\ell''$, has the opposite sign but is smaller, by a
factor between $1.3$ and $2$ at $b=1$ and between $2.7$ and $6$ for $b\ge3$. (Both statements about $\psi_F$ hold at
$\ell=\ell_{\rm sys}$ for all masses and temperatures considered here.) Heavier fields probe shorter distances, and the sum is then
dominated by the systolic geodesics, in line with the fact that Bolza maximises the systole in genus
two~\cite{Schmutz}. For the entropy the same mechanism acts with $\psi_S$ decreasing and convex, which flips both
signs. This picture also explains why the partial spectral sums fail: the information carried by a dozen
geodesics of length $3$ is spread over all eigenvalues, with large cancellations between them.

\paragraph{Scope and limitations.} The geometry is a fixed background: nothing here says that a thermal gas would drive the
surface towards or away from Bolza, which would require a dynamical treatment of the geometry. The vacuum part
of the free energy is not included. The statement is local, about the second variation at Bolza; it does not
say that Bolza is a global extremum on moduli space. Finally, the certificate covers a finite grid of masses and
temperatures. Whether the signs persist for all $b>0$ and $\theta>0$ is open. The sign conditions and the tail
bound depend continuously on $b$ and $\theta$, so the method can be extended to intervals of parameters by
evaluating the weights on parameter balls; we have not done this here.
We assume a positive effective mass. This gives a positive exponential decay margin $\delta-\tfrac12$ in the
geodesic tail estimate. In the massless case the constant surface mode still has finite thermal free energy and
entropy per unit length of the noncompact direction, but the present tail estimate loses its exponential margin;
the massless case and the cold limit $\theta\to0$ require separate analyses.

\paragraph{Method.} The main lesson is the reversal between partial and complete sums. Eigenvalues up to
$\lambda\approx40$ change the answer, so any estimate truncated in modes is unreliable unless it is controlled
up to large eigenvalues. The trace formula turns this ultraviolet problem on the spectral side into an infrared
problem on the geodesic side, where convergence is exponential and every ingredient can be bounded. The same
strategy applies to other symmetric surfaces, such as the Klein quartic in genus three, and to other spectral
quantities with analytic, rapidly decaying weights, for instance heat traces or the thermal energy of
fields with spin.

\appendix
\section{Details of the certificate}\label{app:cert}

\paragraph{Bound on $\ell''$.} Let $\Phi_t:X_0\to X_t$ be the triangle-by-triangle map defined by barycentric
coordinates. It is continuous and Lipschitz, so the image of a closed geodesic $\gamma_0$ is a closed curve of
length $L_t(\gamma_0)\ge\ell_t(\gamma)$, with equality and equal first derivatives at $t=0$. Hence
$\ell''(0)\le\int_{\gamma_0}(B-A^2/4)\,ds\le\int_{\gamma_0}q\,ds$, where $A$ and $B$ are the first- and
second-order changes of the pulled-back metric in the direction of $\gamma_0$ and
$q=\lambda_{\max}(g_0^{-1}G_2)$. The pulled-back metric has the exact polynomial form
$g=(\partial Q\,\partial Q/4-Q\langle\partial Y,\partial Y\rangle)/Q^2$, and the invariants
$\tau=\Tr(g_0^{-1}G_2)$ and $\delta=\det G_2/\det g_0$ are ratios of polynomials of degree at most ten. We bound
them on $2.5\times10^6$ ($F_A$) and $5.6\times10^6$ ($F_B$) adaptive cells, using a second-order Taylor
expansion at the centre of each cell, a third-order remainder and a bound on rounding errors. The maximum of $q$
is $8.084$ for $F_A$, away from the vertex. For $F_B$ the pointwise maximum is $38.2$, attained at the vertex
$P$ of the octagon. Since the eight vertices are one point of the surface, with injectivity radius equal to half
the systole, a closed geodesic spends at most a fraction $2s/\mathrm{sys}$ of its length in the ball $B(P,s)$.
Layering the bound in $s$ gives $c=15.93$. Empirically $\max\ell''/\ell$ is $1.09$ ($F_A$) and $2.45$ ($F_B$)
among the enumerated geodesics, consistent with these bounds.

\paragraph{Sum over windings.} The weights are $\psi_F=-\frac{\ell}{2\sinh(\ell/2)}\frac{1}{2\pi}\sum_{n\ge1}f_n$ and
$\psi_S=\frac{\ell}{2\sinh(\ell/2)}\frac{1}{2\pi}\sum_{n\ge1}k_n$, with $f_n=(1+\delta d)e^{-\delta d}/d^3$,
$k_n=n^2e^{-\delta d}(\delta^2d^2+3\delta d+3)/(\theta^3d^5)$ and $d=\sqrt{\ell^2+(n/\theta)^2}$. We sum the first
$N$ windings with Taylor jets in Arb and bound the rest by Cauchy's estimate: for $a=n/\theta\ge2(|c|+1)$ and
$|z-c|\le1$ one has $0.866\,a\le\mathrm{Re}\,d$ and $|d|\le1.119\,a$, so each term is bounded on the disc by an
explicit function of $a$ whose sum over $n>N$ is a geometric-type series; the $k$-th Taylor coefficient of the
remainder is then at most its maximum on the disc.

\paragraph{Signs of the weights.} On $[12,120]$ the signs of $\psi_X'$ and $\psi_X''$ were verified in Arb on
each interval of the grid of step $0.02$ up to $40$ and $0.25$ up to $120$, separately for each pair $(b,\theta)$.
For $\ell\ge120$ let $u_n(\ell)>0$ be the $n$-th term of $|\psi_X|$, prefactor included. Then
$(\log u_n)'\le-(\tfrac12-\tfrac1{120})$ and
$|(\log u_n)''|\le\ell^{-2}+\tfrac14\mathrm{csch}^2(\ell/2)+C\ell^{-2}+(\delta+E/\ell)/\ell$, with $(C,E)=(6,3)$ for
$F$ and $(12,5)$ for $S$. Since $u_n''=u_n[(\log u_n)'^2+(\log u_n)'']$ and the bounds give
$(\log u_n)'^2>|(\log u_n)''|$ at $\ell=120$, where they are tightest, every $u_n$ is decreasing and convex, and so
is $|\psi_X|$; with the signs of the prefactors this is the claim.

\paragraph{Tail bound.} Let $T(x)=\sum_{\ell\le x}\mathrm{chord}$. Then $T(x)\le\bar T(x)=A_wP(\rho_w(x))/(2\sinh w)$,
where $A_w=\mathrm{Area}(F)\cosh w+\mathrm{Per}(F)\sinh w+2\pi(\cosh w-1)$ is the area of the $w$-neighbourhood of
$F$ (hyperbolic Steiner formula), $P(r)=(\cosh(r+r_0)-1)/(\cosh r_0-1)$ is a packing bound with
$r_0=\mathrm{sys}/2$, and $\cosh\rho_w=1+(\cosh x-1)\cosh^2w$; the best $w\in\{0.3,\dots,0.8\}$ is used. With
$\omega=|\psi_X'|$, which is decreasing for $\ell\ge12$, summation by parts gives
$\sum_{\ell>14.4}\mathrm{chord}\,\omega(\ell)\le-\omega(14.4)\,T(14.4)+\sum_i\bar T(x_i)\,[\omega(x_{i-1})-\omega(x_i)]
+\int_{120}^\infty\bar T\,|\psi_X''|$, where $T(14.4)$ is replaced by a lower bound from the enumeration and
$\bar T$ is evaluated at the right end $x_i$ of each grid interval. For the last integral we use
$|\psi_X''|\le(A_1^2+B_1)|\psi_X|$ with the constants of the previous paragraph, $\bar T(x)\le Ke^x$ and
$\sum_n u_n\le G(\ell)P_X(\ell)\,e^{-\delta\ell}$ with
$G(\ell)=\tfrac{\theta}{2}\sqrt{\pi(1+\sqrt2)\ell/\delta}+(1-e^{-\delta/\theta})^{-1}$; the result is below $4\times10^{-32}$
($F$) and $6\times10^{-30}$ ($S$) for $b=1$, and smaller for heavier fields.

\paragraph{Enumeration.} Completeness follows from the Voronoi property of the Dirichlet domain: the geodesic
segment from $o$ to $g\cdot o$ crosses only tiles whose centres lie within distance $d(o,g\cdot o)$ of $o$, and
consecutive tiles share a side, so a breadth-first search through side-pairings reaches every element with
$d(o,g\cdot o)\le D$. If the axis of $g$ meets $F$ and $\ell(g)\le L$, then
$\cosh d(o,g\cdot o)\le1+(\cosh L-1)\cosh^2R_{\rm circ}$, where $R_{\rm circ}$ is the circumradius of $F$; for
$L=14.45$ this gives $D=17.9755<17.98$. The search is carried out in Arb as described in
Sec.~\ref{sec:proof}; an a posteriori check confirms that no two retained centres in neighbouring cells are
closer than $1$, so the list has no duplicates.

\section*{Statements and Declarations}

\paragraph{Funding.} This study was financed in part by the Coordena\c{c}\~ao de Aperfei\c{c}oamento de Pessoal de
N\'ivel Superior -- Brasil (CAPES) -- Finance Code 001. The funding source had no role in the design of the
study, the analysis, or the decision to publish.

\paragraph{Competing interests.} The author has no relevant financial or non-financial interests to disclose.

\paragraph{Data availability.} All scripts, the certificate outputs, and the data behind every table and figure
are available at \url{https://github.com/rosevaldoufpr/bolza-thermal-hessian} (release v1.1, which contains the
programs of Sec.~\ref{sec:proof}) and archived at Zenodo,
\url{https://doi.org/10.5281/zenodo.24895295} (concept DOI, resolving to the latest version); the version
used for the theorems, v1.1.0, is \url{https://doi.org/10.5281/zenodo.25019623}. The large intermediate
files of the enumeration are regenerated by \texttt{run\_all.sh}. The finite-element data of Fig.~\ref{fig:partial}
are provided as data only and are not part of the certificate.

\paragraph{Use of AI tools.} An AI system (Claude, Anthropic) was used under the author's direction to write and
run the code for the enumeration and the interval-arithmetic certificate, to draft the text, and to check the
references against publisher and arXiv records. A second AI system (ChatGPT, OpenAI) was used for an
independent pre-submission review of the manuscript and the code, whose points were addressed in this version.
The author defined the problem and the model, reviewed the results and the text, and takes full
responsibility for the content. All code and outputs are public, so that every computation can be rerun
independently.

\paragraph{Author contributions.} The author is the sole contributor to this work.

\paragraph{Ethics approval.} Not applicable.

\end{document}